\pdfoutput=1
\documentclass[11pt]{article}
\usepackage[super]{galley}
\usepackage{tabularx}

\newenvironment{bodytable}{\par\smallskip\begin{center}\small}{\end{center}\smallskip}

\title{How Many Researchers Has Your\\Data Enabled?}
\subtitle{An S-index for the Spread of Shared Data}
\author[1,*]{\orcid{0009-0002-1442-304X}Taom Sakal}
\author[2]{Luke Sakal}
\affil[1]{Independent}
\affil[2]{California State University, Chico}
\affil[*]{Corresponding author: \email{taomsakal@gmail.com}}
\renewcommand{\shorttitle}{An S-index for the Spread of Shared Data}
\date{}

\begin{document}
\maketitle

\begin{abstract}
Data sharing accelerates discovery and is increasingly required by funding agencies, yet traditional career metrics reward papers and citations. We present the spread-index (S-index), a simple scientist-level metric to measure and incentivize FAIR data sharing. A researcher’s S-index is the number of unique people who have authored a scientific output citing any of that researcher’s datasets, excluding each dataset’s own authors. By counting each user once across all of a researcher’s datasets, the metric gets at the core of what it means to share useful data. This simplicity and directness make the S-index easy to adopt and difficult to game. We show, in a pilot study of 13,627 OpenAlex researcher profiles, that the S-index is non-redundant with citation count and h-index, is higher among scientists who invest in data sharing, and can surface “hidden stewards”—scientists whose data is widely used but whom traditional metrics overlook.
\end{abstract}

\section{Introduction}

Data sharing has become a mandate without a reward. The 2023 National Institutes of Health (NIH) Data Management and Sharing Policy requires NIH-funded researchers to submit and follow data sharing plans,\cite{ref1} and scientific advancement increasingly relies on researchers sharing their data. Yet career progression often focuses on metrics measuring paper production and impact, such as citation count and h-index. Such metrics ignore those who spend months cleaning, documenting, and sharing datasets. This is not only unfair; it also discourages the open science practices that accelerate discovery.

To help resolve this issue, the NIH ran a contest to develop an “S-index,”\cite{ref2} a scientist-level metric that both measures and incentivizes data sharing. Many potential S-indices were developed, creating a family of such metrics. The spread-index, presented here, is one of these and focuses on answering a single, fundamental question: “How many researchers has your data enabled?” By this, we mean: how many unique researchers have used your data to create at least one \textit{scientific output}?

\begin{figure}[t]
  \centering
  \includegraphics[width=\textwidth]{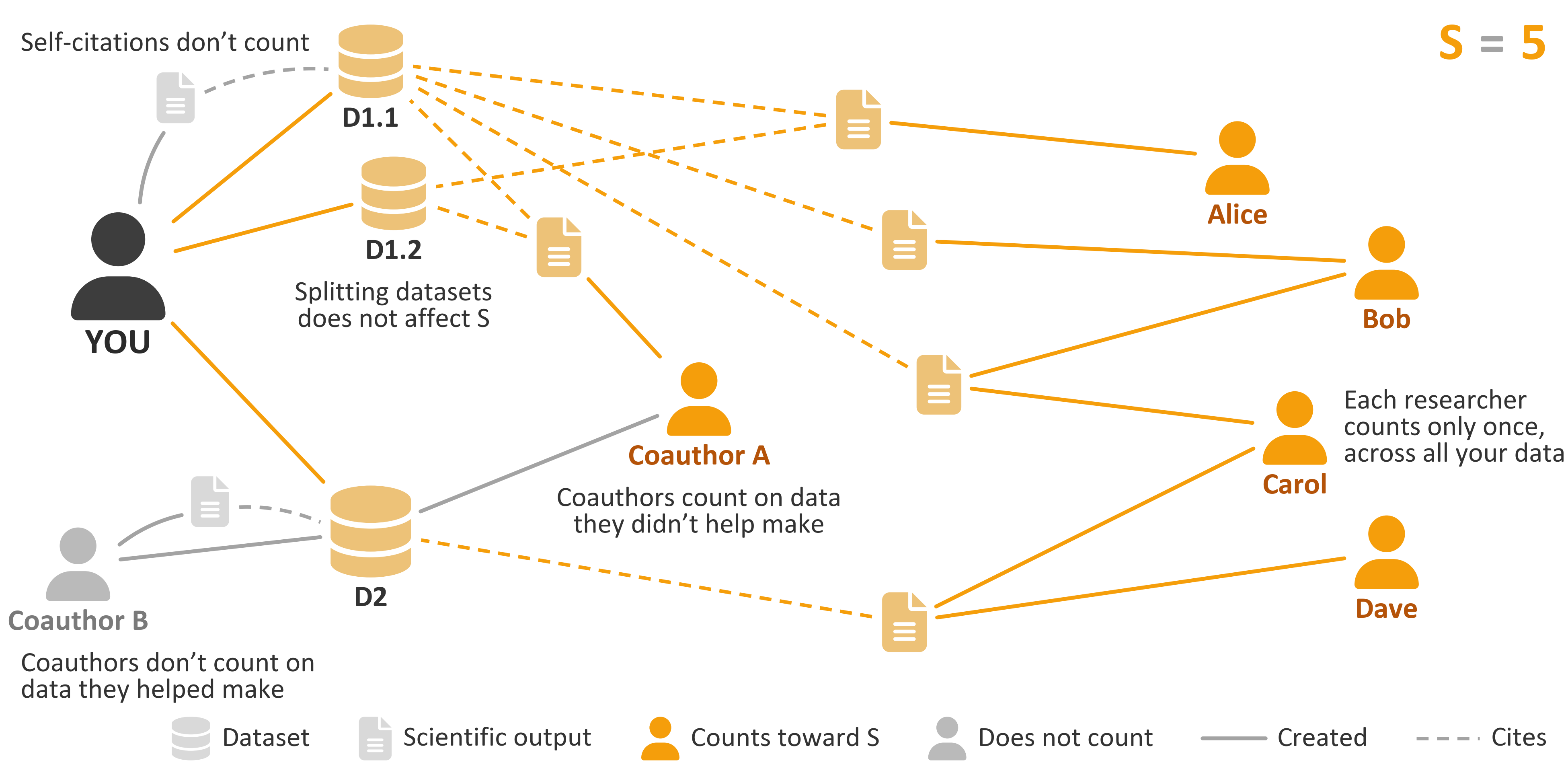}
  \caption{Illustration of an S-index count. You created datasets D1.1 and D1.2 (one dataset split into two versions) and, with Coauthors A and B, dataset D2. Five qualifying researchers (Alice, Bob, Carol, Dave, and Coauthor A) count toward your score, so $S = 5$. Self-citations do not count, splitting a dataset does not change $S$, each researcher counts only once across all your data, and coauthors count only on data they did not help make.}
  \label{fig:1}
\end{figure}

\begin{itemize}
  \item A scientific output is a paper, preprint, dissertation or thesis, book, book chapter, review, letter, report, or a dataset directly used to create one of these.
  \item A researcher contributes to your S-index if they have authored a scientific output that cites any dataset you have authored. (You and any coauthors \textit{on each specific dataset} are excluded from that dataset’s contribution to your count.)
  \item Each researcher is counted only once, regardless of how many of your datasets they use or how many times they use them.
  \item For computational purposes, a dataset is any deposit labeled “dataset” or similar with a persistent identifier. Controlled-access datasets with a documented request path also qualify.
\end{itemize}
By counting researchers enabled rather than the number of datasets published or citations accumulated, we directly quantify what it means to “share useful data.” By considering all of a researcher’s datasets as one unit, we resist gaming and sidestep technical ambiguities such as dataset versioning. The simplicity of the index allows rapid implementation and universal understanding. Every researcher knows $S = 30$ means that their data has enabled 30 others to produce research (see \hyperref[fig:1]{Figure~\ref*{fig:1}} for an example). The metric is designed to be transparent in order to build trust and make its strengths and limitations clear.

To distinguish our metric from other S-indices developed during the contest\cite{ref3,ref4,ref5} and before,\cite{ref6} we call ours the \textit{spread}-index, as it directly measures the spread of one’s shared data. However, here we refer to it as “the S-index” or “our S-index” for concision.

\section{Definition and Design}

Let $R$ be a researcher and let $S(R)$ be that researcher’s S-index. Let $D$ be the set of all datasets with $R$ as an author. For each dataset $d$ in $D$, let ${A}_{d}$ denote the set of authors of dataset $d$. This includes $R$ along with any dataset coauthors.

Let ${U}_{d}$ be the set of researchers who have authored a scientific output that cites dataset $d$. The S-index for researcher $R$ is then defined as
\[
  S(R)=\left|\bigcup_{d\in D} \left({U}_{d}\setminus {A}_{d}\right)\right|
\]

In computational terms: (1) for each dataset $d$, identify all users ${U}_{d}$; (2) exclude that dataset’s authors ${A}_{d}$ to obtain valid users; (3) take the union across all datasets to get unique users; and (4) count the resulting unique users.

One can also define a dataset-level S-index as the number of unique researchers a \textit{specific dataset} has enabled. For dataset $d$, the dataset S-index is
\[
  {S}_{\mathrm{data}}(d)=\left|{U}_{d}\setminus {A}_{d}\right|
\]

In computational terms: for dataset $d$, identify all users ${U}_{d}$, exclude that dataset’s authors ${A}_{d}$ to obtain valid users, and count the result. Most of what we discuss about the scientist-level S-index applies analogously to the dataset-level version.

The S-index is an opinionated metric and relies on four major design choices.

\begin{enumerate}
  \item \textbf{Count people, not things.} \textit{Unique researchers enabled} is the natural unit of measurement and directly captures what it means to “share useful data.” By counting the researchers who use your data, we quantify “sharing”; by requiring they produce a scientific output from it, we verify the data was “useful.” We avoid counting proxies such as datasets, citations, or downloads. Measuring spread indirectly measures impact too, assuming impactful data spreads.
  \item \textbf{Aggregate users across all datasets.} Aggregation limits gaming through network strategies or dataset splitting. It also sidesteps technical ambiguities such as whether version 2.0 counts as a “new” dataset, or whether two closely related datasets should count as one. This allows researchers to structure and version their data in whatever way best serves their communities rather than optimizing their S-index.
  \item \textbf{Exclude coauthors at the dataset level.} Excluding coauthors per dataset pushes for usability outside a researcher’s immediate circle without over-punishing collaboration. Coauthor exclusion also prevents reuse by consortium members from inflating the count for their own dataset, and creates a clear narrative: “Want a higher $S$? Make your data so good that strangers can publish with it.”
  \item \textbf{Be simple.} Simplicity not only makes the S-index quick and cheap to implement, but also builds trust. No metric is perfect, and all have tradeoffs or flaws.\cite{ref7} A deeply nuanced but complex metric may have its inevitable flaws and biases hidden behind its complexity, and so may see limited or slow adoption. The S-index strives to be transparent. Its limitations are obvious and the meaning of a single point is clear. The hope is that this makes the index understandable, leading to quicker adoption, and makes it clear to researchers how to raise their score, leading to behavioral change.
\end{enumerate}

These design choices counter the limits of previous metrics, which often conflate impact with sharing. For example, the data-index rewards downstream citation impact, while the u-index combines citation counts, citation context, and resource age.\cite{ref8,ref9} Other metrics, like the OmicsDI score,\cite{ref10} which sums five separately normalized usage signals, or the SCIENCE-index,\cite{ref11} which builds on machine-learning predictions of career progress, are complex or rely on opaque calculations with subjective weightings. Direct adaptations of traditional bibliometrics like the h-index\cite{ref12} rely heavily on dataset counts, making them sensitive to versioning, dataset splitting, and cross-field differences in how many datasets researchers typically produce.

The S-index focuses on spread, rather than depth. This is done to incentivize FAIR (findable, accessible, interoperable, and reusable) data. To increase depth (the number of uses), a dataset need only serve a single lab’s ongoing needs. To increase breadth (enabling new researchers), data must be FAIR in order to reach a large audience. A dataset seeing heavy reuse by few people may signal a sharing problem, one where valuable data is trapped within a narrow network.

Many classic gaming strategies fail against the S-index. “Salami-slicing” and other least-publishable-unit methods fail because we count users once across all datasets and versions. Self-citation fails because authors are excluded from their own datasets. Network strategies like citation rings or reciprocity networks face hard ceilings; a closed group of 20 researchers can boost each member by at most 19. Schemes that fabricate preprints with fake authors to cite one’s own datasets are clearly fraudulent and visible if audited.

We deliberately avoid additional complexity, such as field normalization or composite metrics. Field normalization requires drawing boundaries or applying statistical adjustments that may obscure the metric’s meaning. Composite metrics, almost by definition, are more opaque and confusing than a direct metric. They may also require re-tuning and updating in the changing research landscape. The S-index instead relies on the intuition that comes with simplicity. Scientists know their own fields and have the experience to judge what a typical number is for a given field, career stage, dataset age, and level of metadata coverage.

Another advantage of simplicity is psychological. Some scientists may not use normalized or composite metrics due to the friction in understanding and explaining them, and such metrics may not change their behavior if it is not clear how to increase their score.

This is not to say that normalized or composite metrics are bad; they simply make different tradeoffs. Their complexity can give them far more nuance and balance than a simple metric like ours. The winners of the NIH S-index contest produced excellent implementations of such normalized or composite metrics. These include Scholar Data,\cite{ref3} the SHARE Index,\cite{ref4} and the Data Sharing Index.\cite{ref5} Metrics should assist human judgment, not replace it. They are tools in the toolbox of decision making, and a combination of tools, both simple and complex, is often required.

\section{Testing and Validation}

\begin{figure}[!htbp]
  \centering
  \includegraphics[width=0.90\textwidth]{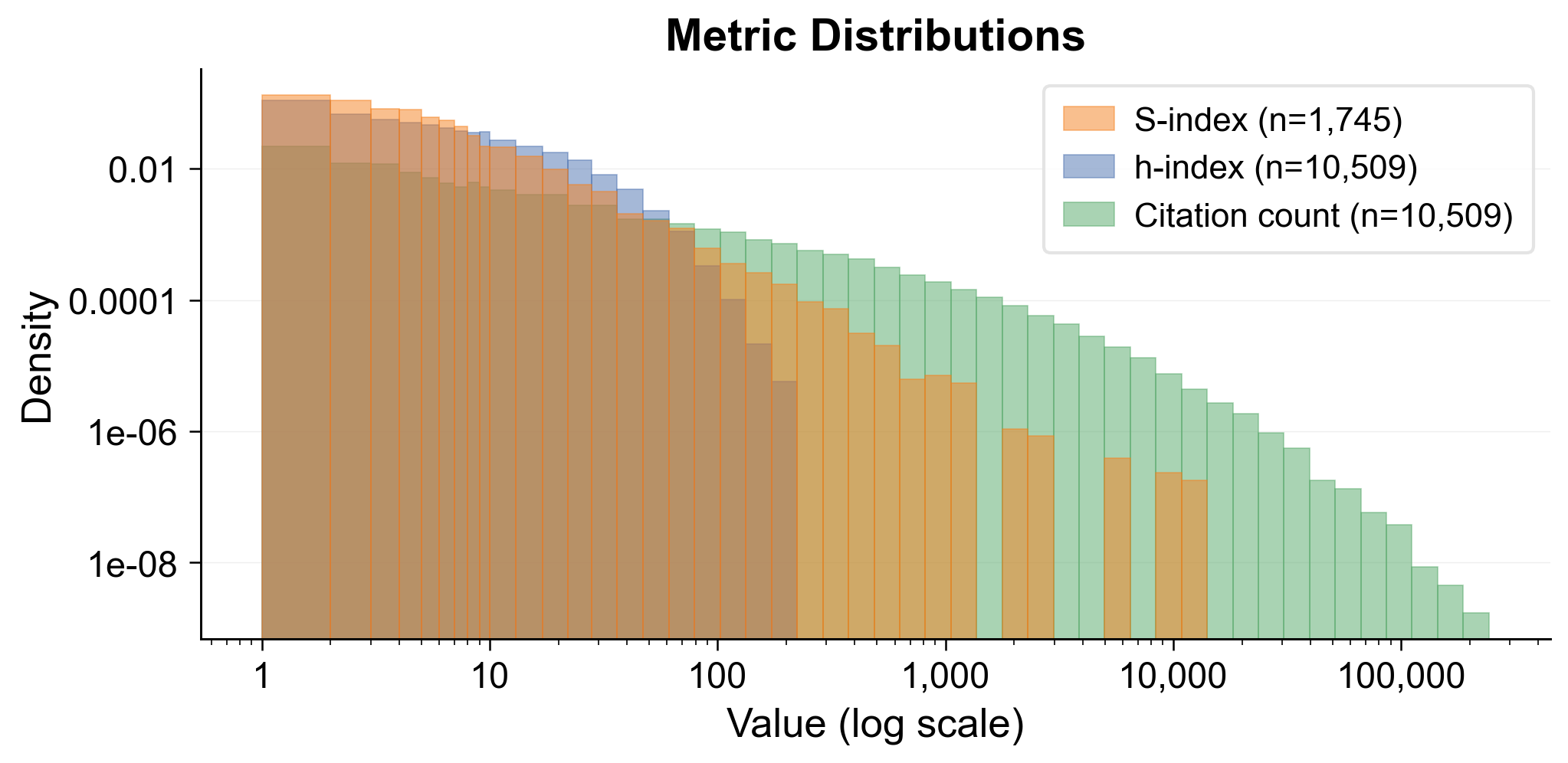}
  \caption{Log-log plot of S-index score distribution in our sample, compared to h-index and citation count. These values are for scientists with non-zero metric scores. (87.2\% of scientists had $S = 0$.) Notice that the S-index is not as compressed as the h-index, but not as heavy-tailed as citation count.}
  \label{fig:2}
\end{figure}

We conducted a pilot study on 13,627 author profiles with at least one dataset. These profiles came from 139,472 dataset-author observations sampled via OpenAlex, which were then cleaned and resampled to reduce team-size and dataset-count biases. \hyperref[fig:2]{Figure~\ref*{fig:2}} shows the resulting distribution of scores.

With this data we asked three questions: Does the S-index give new information? Does it measure what we claim? And does it recognize those overlooked by traditional metrics?

\begin{figure}[!htbp]
  \centering
  \includegraphics[width=0.60\textwidth]{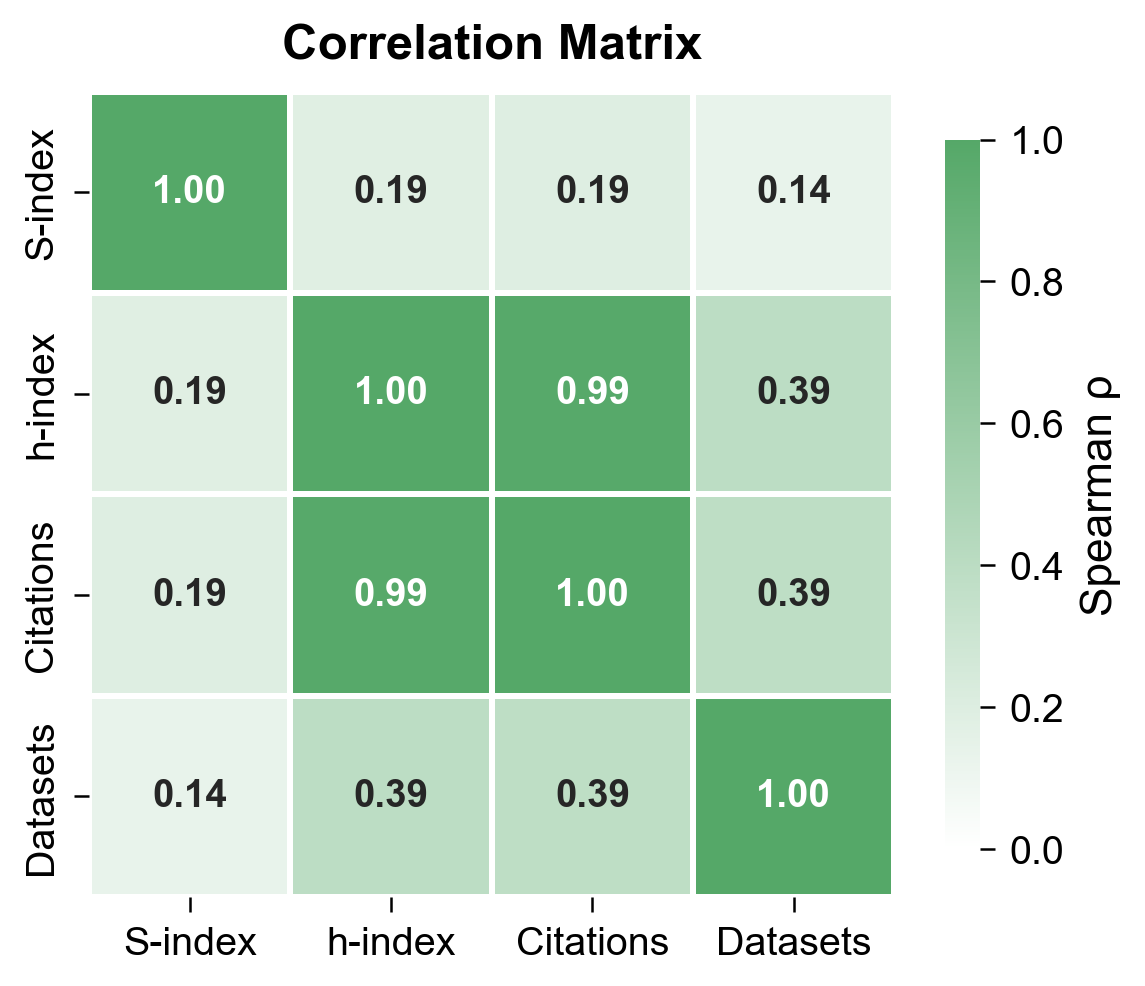}
  \caption{Correlation matrix (Spearman $\rho$) between a scientist’s S-index, h-index, citation count, and number of published datasets ($n = 13{,}627$).}
  \label{fig:3}
\end{figure}

For the first test, we used conditional entropy after quantile binning to quantify how much new information the S-index provides beyond the h-index. If the S-index were merely a proxy for the h-index, conditional entropy would be near zero. Instead, among researchers with $S > 0$, we found that 98.2\% of the S-index’s information content remains after accounting for the h-index. Rank correlation tells the same story: the correlation between the S-index and the h-index is low both across the full sample (Spearman $\rho = 0.187$; \hyperref[fig:3]{Figure~\ref*{fig:3}}) and among researchers with $S > 0$ ($\rho = 0.190$). Together, these results show that the S-index is largely non-redundant with the h-index and captures distinct information.

\begin{figure}[tp]
  \centering
  \includegraphics[width=\textwidth]{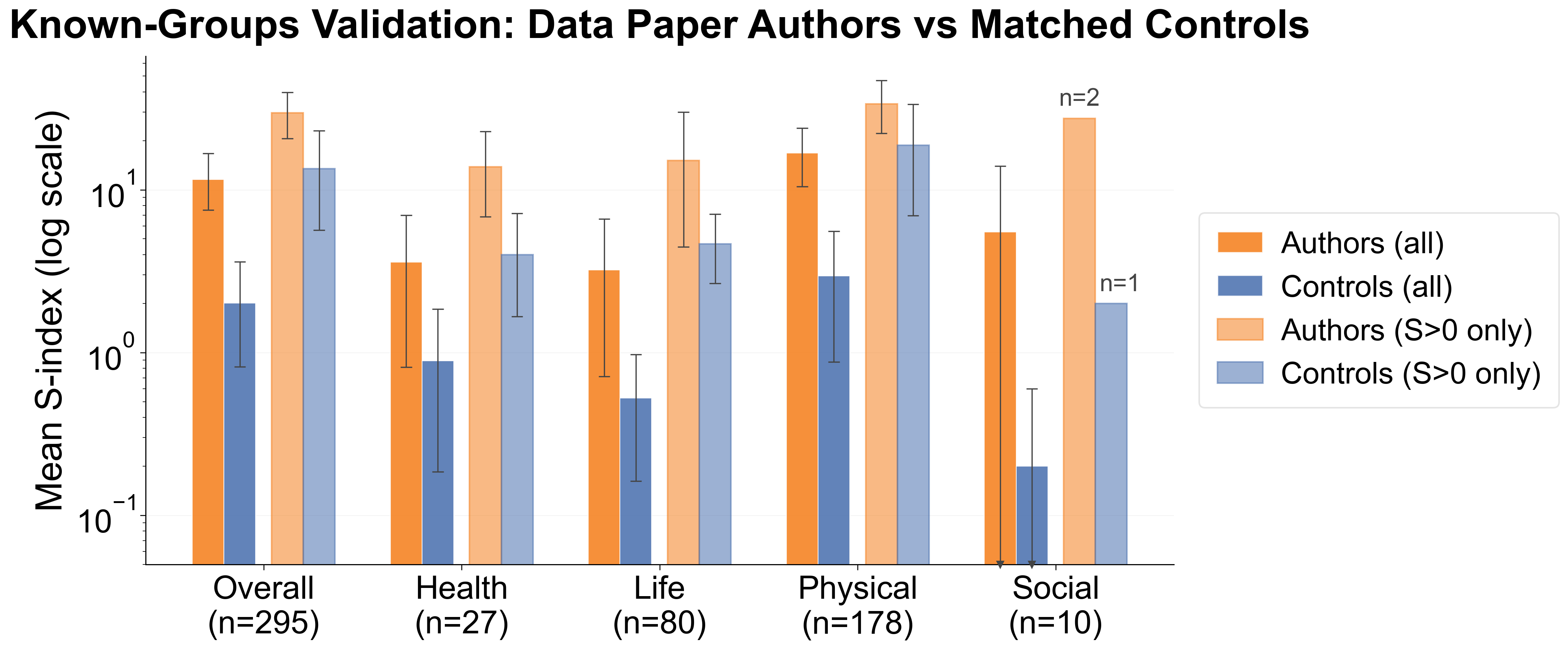}
  \caption{Mean S-index for data paper authors (orange) and matched controls (blue) across domains (log scale; 295 matched pairs). Darker bars include all pairs while lighter bars include only researchers with $S > 0$ in each group. Error bars are 95\% bootstrap confidence intervals of the mean; downward triangles mark intervals extending below the axis.}
  \label{fig:4}
\end{figure}

For the second test, we used known-groups validation. We compared the S-indices of researchers who explicitly invested in data sharing (as evidenced by having publications in data journals with strict standards, such as \textit{Scientific Data} or \textit{Earth System Science Data}) against controls matched on domain and h-index. We found data paper authors were about 2.6 times as likely to have $S > 0$ (39.0\% vs. 14.9\%). Furthermore, in direct paired comparisons, data paper authors outscored their matched controls 3.5 times as often as the reverse. This suggests that those who demonstrably prioritize data sharing score higher, though the association was concentrated in Physical Sciences (\hyperref[fig:4]{Figure~\ref*{fig:4}}).

\begin{figure}[!htbp]
  \centering
  \includegraphics[width=0.64\textwidth]{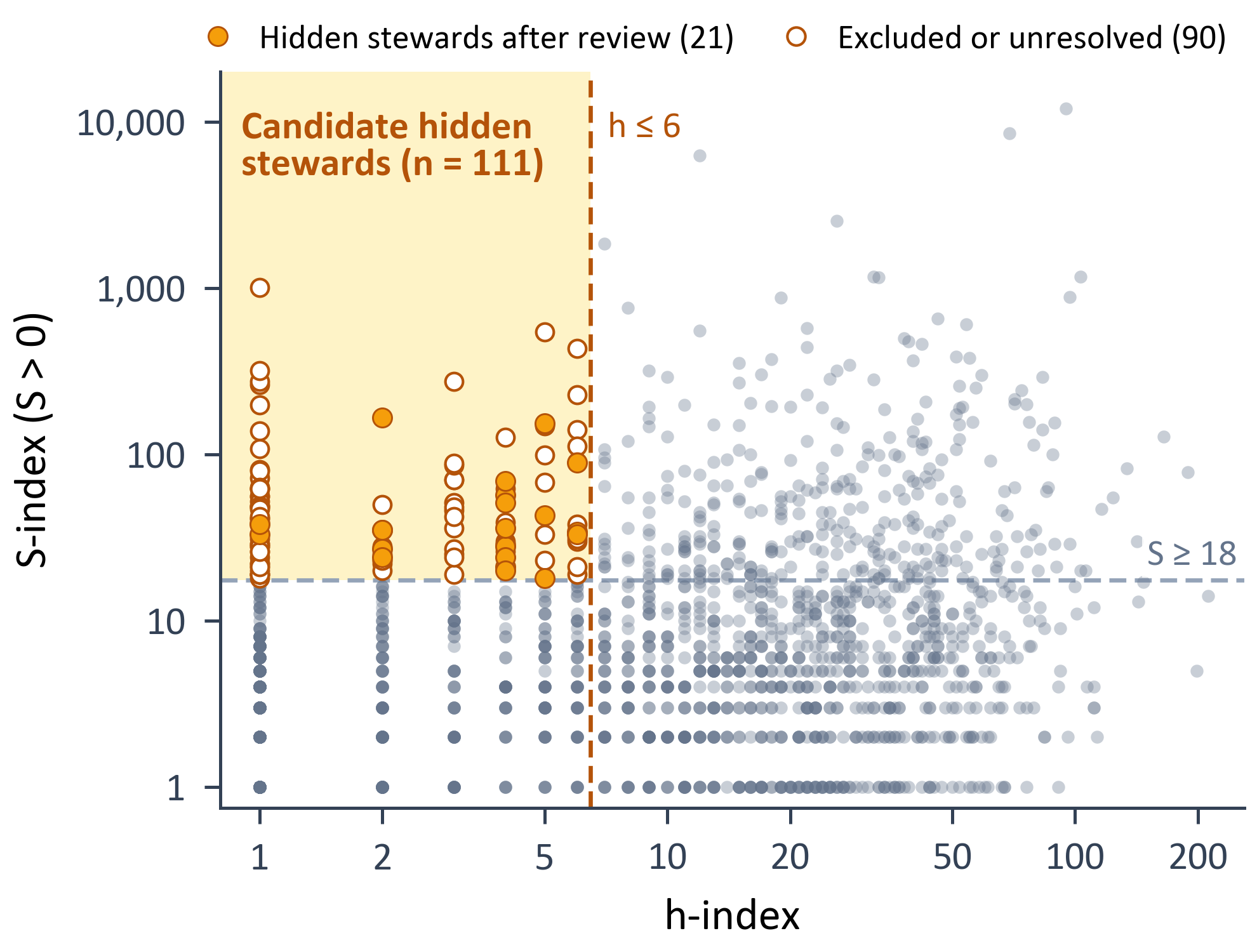}
  \caption{The shaded region contains scientists with median-or-below h-indices across the full sample ($h \leq 6$) and upper-quartile S-indices among those with $S > 0$ ($S \geq 18$). All 1,745 scientists with $S > 0$ have $h \geq 1$ and appear on the log-log axes; 111 fall in this candidate “hidden stewards” region and may be overlooked by traditional metrics. Filled points mark the 21 candidates who held up on review (\hyperref[sec:S1]{Supplement~S1}). The S-index can help us recognize and reward such scientists.}
  \label{fig:5}
\end{figure}

For the final test, we searched for “hidden stewards”—researchers with high S-indices but h-indices at or below the median. We identified 111 such candidates, as shown in \hyperref[fig:5]{Figure~\ref*{fig:5}}. Large language model (LLM) review of the candidates (using Claude Opus 5.5 and ChatGPT 6.1 Sol) retained 21, left 2 unresolved, and excluded 88 due to metadata issues such as non-data resources indexed as datasets or author-profile errors (\hyperref[sec:S1]{Supplement~S1}). This suggests that the S-index can surface scientists whom traditional metrics overlook, but metadata issues can produce many false “hidden stewards.”

For all three of the above tests, similar results held when we replaced h-index with citation count. Full methodology, figures, and statistical details appear in the \hyperref[sec:S1]{Supplement}. We caution that this is a pilot study, and a more rigorous analysis on a more complete corpus should be done. Many datasets are cited only informally, so those citations do not appear in the metadata. This pulled S-index scores downward throughout the study. In particular, 87.2\% of researchers in our sample had $S = 0$. \hyperref[sec:S1]{Supplement~S1} details further limitations.

\section{Discussion}

Our S-index measures how far data has spread beyond its original creators. However, the metric’s goal is not just to measure FAIR data sharing, but also to incentivize it. Under current incentives, data sharing is often an afterthought handled at publication. But should $S$ become a career metric, as citation count and h-index currently are, a positive feedback loop may arise: sharing useful data enables other researchers, which increases your S-index, which can improve grant and career prospects, which gives further motivation and resources to invest in data sharing. The hope is that, seeking high S-indices, researchers will invest in documentation and FAIR compliance. They will also invest in data quality and impact, as low-quality or useless data will not spread through research networks. Excluding coauthors at the dataset level aids this behavioral shift. While coauthors and collaborators can easily ask clarifying questions, strangers might not, creating pressure for FAIR-compliant data that stands alone.

With the S-index or similar indices, a researcher might consult data librarians during study design, adopt standardized formats, and plan documentation from day one. Likewise, a researcher sitting on a useful dataset may put in the extra effort to make it public and FAIR, as such a dataset has their entire field as a potential user base. Diversification in data is also encouraged, as deep specialization may eventually saturate a researcher’s potential user pool. Datasets that bridge fields naturally encounter more potential users. This could help counteract the current career downsides of interdisciplinary science, which include lower productivity,\cite{ref13} diminished funding success,\cite{ref14} and tenure-review uncertainty.\cite{ref15}

Finally, the S-index can help identify and recognize “hidden stewards”—\allowbreak{}researchers who are overlooked by traditional metrics yet whose datasets have enabled extensive downstream research (\hyperref[fig:5]{Figure~\ref*{fig:5}}). By identifying and rewarding these researchers, the S-index could make data sharing a more viable path to career progression.

\subsection{Implementation and Future Directions}

The S-index is practical and cheap to implement. It processes metadata rather than the underlying data and builds on universal standards like DOIs. The pilot study here used OpenAlex, which aggregates metadata from Crossref, the Microsoft Academic Graph, and other sources.\cite{ref16} API queries on 5 November 2026 showed coverage of approximately 29.2 million datasets and 318.2 million works in the core corpus, alongside 95.6 million author profiles. Adding OpenAlex’s expansion pack (XPAC), which contains additional DataCite and repository records, extends coverage to approximately 75.4 million datasets and 445.1 million works.\cite{ref17} This all remains within the free and open science ecosystem. Scopus and Web of Science could expand coverage even further. We estimate that hosting local copies of the open databases and serving around 100,000 queries per day would cost \$13,500 to \$50,500 annually (\hyperref[sec:S2]{Supplement~S2}).

For users calculating their S-index, we have built a straightforward web interface. It consists of a brief description of the index alongside a search bar where one can enter a name, ORCID iD, or OpenAlex ID. The S-index is then displayed, along with a breakdown of the datasets and enabled scientists. Users can exclude specific datasets or filter by citing output type and recalculate their index (\hyperref[sec:S3]{Supplement~S3}). The site can be found at \href{https://s-index.science}{s-index.science}. As we may not maintain the site indefinitely, source code is available at \url{https://github.com/szakal-byt3/s-index-backend} and \url{https://github.com/szakal-byt3/s-index-frontend} for those wishing to set up their own versions.

A primary future direction is to detect informal or missing citations. Manual and LLM inspection of the data revealed that many researchers had missing citations and datasets. Missing dataset and citation links suppress observed S-indices, while misclassified resources and identity errors can inflate or deflate them. To address missing citations, one approach is AI-based informal citation detection. This would let the S-index apply to time periods or fields in which formal data citation is scarce.\cite{ref18} Text-mining techniques can already boost detection,\cite{ref19} and integration of LLMs may improve this further.\cite{ref20,ref21} For example, an LLM pipeline could read a paper, flag informal data citations, and verify the cited dataset and its DOI online (\hyperref[sec:S2]{Supplement~S2}). Promising non-LLM approaches and curated corpora also exist.\cite{ref22,ref23}

Another future direction concerns the inherent lag of the S-index. A dataset cannot be cited until someone has used it to create a scientific output. Such lag exists for any metric that relies on citations. We accept this limitation because creation of a scientific output is the cleanest signal that the dataset was useful, and we incorporate preprints and theses to reduce lag. However, for very early-career researchers, this still may not be enough. A projected S-index could be a solution. This would be an estimate of a researcher’s future S-index from early proxies such as dataset views and downloads. Projection models could range from a simple downloads-to-users conversion rate to machine-learning models and would need to be fit and validated on datasets old enough for their S-indices to stabilize.

If the S-index is adopted, we expect it to spawn numerous derivative metrics such as field- or time-normalized versions, as well as analogous metrics for software or lab protocols.

\section{Conclusion}

The S-index described here measures and encourages the sharing of useful and FAIR data. The definition is natural, simple, and applicable to all fields. With it, researchers gain a verifiable CV metric, universities gain tenure criteria for data sharing, repository operators gain an indicator built on their core services, and funders can assess whether their investments produced reusable data.

Should this metric and others like it take hold, scientists who spend time sharing and stewarding data can finally receive the career recognition they deserve. By aligning career incentives with collaboration, such metrics can help researchers advance by enabling others to advance.

\section*{Acknowledgments}

This work received an Honorable Mention in the NIH Data Sharing Index (S-index) Challenge.\cite{ref2,ref24} We thank Michael Chiang, Amberlynn Reed, and many others at the NIH and National Eye Institute for creating and supporting the S-index Challenge.

\begin{declarations}
  \item[Contributions] Taom Sakal designed the metric, wrote the manuscript, conducted the analysis, and designed the website. Luke Sakal created the core API/data-gathering code, made the cost estimates, reviewed technical feasibility, and implemented the website. LLMs (including ChatGPT 6.1 Sol, ChatGPT 6 Astra, Claude Opus 5.5, Claude Fable 5.2, and Gemini 4 Neon) were used to generate code, assist in the design of the pilot study, produce early drafts of the text, and check the manuscript and analysis for errors.
  \item[Competing interests] This research arose from the NIH S-index contest, in which the authors competed against other S-indices for a monetary prize.
  \item[Funding] This work received no dedicated funding. The authors received a cash prize as part of the Honorable Mention in the NIH Data Sharing Index (S-index) Challenge.
  \item[Code availability] The analysis code for the pilot study is available at \url{https://github.com/taomsakal/S-index-analytics}. Source code for the web interface is available on GitHub at \url{https://github.com/szakal-byt3/s-index-backend} and \url{https://github.com/szakal-byt3/s-index-frontend}.
\end{declarations}

\supplement
\section{Testing and Validation Methodology and Results}\label{sec:S1}

The statistical analysis presented here is a pilot study. Due to budget and time limitations, it was conducted on a small subsample of citation network data.

\subsection{Collection and Resampling of Data}

Here we describe the data collection methodology used to calculate the S-index for dataset authors in our validation study. The pipeline draws exclusively from the OpenAlex API to collect datasets, authors, and citation relationships. Authors are identified throughout by OpenAlex IDs, which serve as the primary key for all calculations.

The OpenAlex API does not support directly querying for random scientists with at least one dataset. We therefore employed a multi-stage sampling procedure:

\begin{enumerate}
  \item Query OpenAlex for works of type \textit{dataset} with at least one author, using the native \textit{sample} parameter.
  \item For each sampled dataset, randomly select one author with a valid OpenAlex ID.
  \item For this observation, record the following information: h-index, total cited-by count, total datasets authored, team size on the sampled dataset, publication counts across the four top-level scientific domains (Life Sciences, Social Sciences, Physical Sciences, and Health Sciences) plus unclassified works, and article counts in \textit{Scientific Data}, \textit{Earth System Science Data}, \textit{GigaScience}, and \textit{Biodiversity Data Journal}.
  \item Calculate the S-index for that author:
  \begin{enumerate}
    \item Retrieve all cited datasets authored by the researcher (uncited datasets are excluded for efficiency, as they do not affect the S-index).
    \item For each cited dataset, retrieve all citing works via OpenAlex.
    \item Filter citing works to qualifying scientific output types: journal articles, book chapters, dissertations, preprints, books, reviews, letters, reports, and datasets.
    \item For each citing dataset, check whether it has at least one direct citation from a qualifying non-dataset output; include it if so and exclude it otherwise. This gives the final list of qualifying scientific outputs.
    \item Across each cited dataset’s qualifying citing outputs, extract all author IDs, then exclude the target author and any coauthors on that dataset. This gives the unique citing authors for that dataset.
    \item Take the union of unique citing authors across all datasets. The S-index equals the size of this set.
  \end{enumerate}
\end{enumerate}
In this manner we collected 139,472 raw dataset-author observations (raw files dated 2–6 February 2026). To stay within API rate limits, the collection code skipped authors with more than 5,000 cited datasets and recorded their S-index as missing; because no raw observation has a missing S-index, no sampled author appears to have been skipped. Before resampling, we also excluded observations with at least 5,000 indexed datasets and $S = 0$ (23,616 records), filtering the total down to 115,856. Although this filter was intended to catch skipped authors, most excluded observations have few or no citations, so their $S = 0$ is likely genuine. Because authors with many datasets receive very small resampling weights (below), this exclusion has a negligible effect on the resampled data.

Because of our procedure, scientists with many datasets or on small teams are more likely to be sampled. To correct for this bias, we resampled the filtered data using inverse probability weights. For each observation, we recorded the team size $T$ of the dataset in which the researcher was observed and queried the total number of datasets $N$ they had authored. The correction weight is then $w = T/N$. We computed the effective sample size—15,736 observations (13.6\% of the filtered records)—and drew that many observations without replacement (seed 42) with probabilities proportional to $w$, reducing dataset-count and team-size sampling biases within the OpenAlex sampling frame. Because draws were made without replacement, this correction is approximate and under-represents authors on large teams with few datasets.

Finally, the data was screened for institutional and consortium profiles. We also manually removed two outliers: a profile whose display name combined two people, and a profile whose S-index of 84,000 came from reuse of software packages indexed as datasets. We then removed 1,376 resampled observations (317 researchers) whose recorded dataset count was zero. A spot check found their datasets in OpenAlex’s expansion pack (XPAC), which our per-author queries did not search, leaving their S-indices unmeasured. Next, we deduplicated any researcher who was observed multiple times in the resampled data, first by OpenAlex ID (keeping the most complete record) and then by normalized name (keeping the highest h-index, with ties broken by OpenAlex ID); this name matching is a heuristic and can merge distinct people. Names without ASCII letters or digits could not be normalized this way, so those 63 profiles (4 with $S > 0$) were excluded. This gave a final total of 13,627 author profiles. Each researcher’s primary domain is the domain with the most publications; the 909 researchers without domain counts are unclassified and omitted from domain summaries.

\subsection{S-index Distribution}

\begin{figure}[!htbp]
  \centering
  \includegraphics[width=0.90\textwidth]{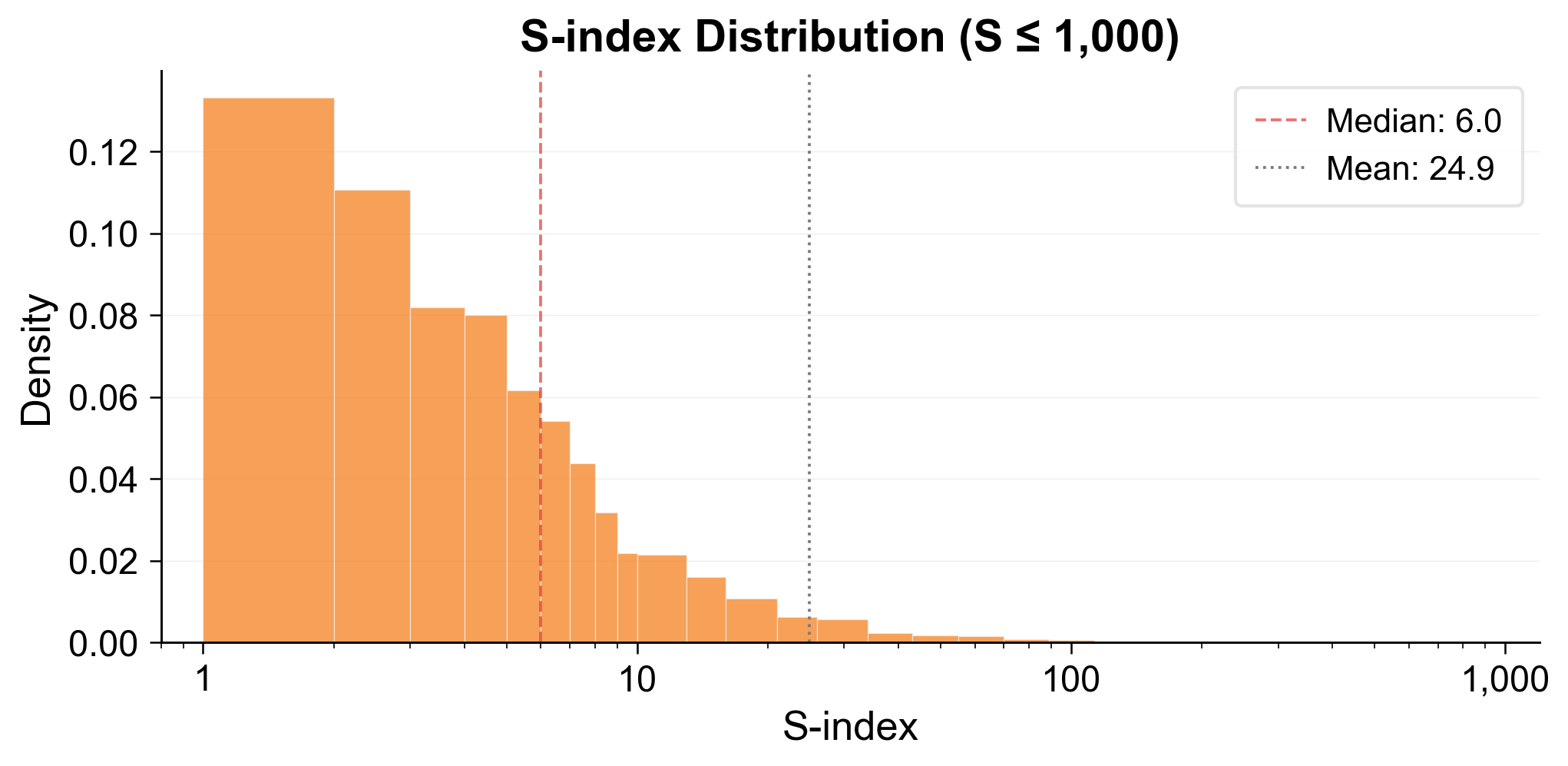}
  \caption{Distribution of S-index values among researchers with $1 \leq S \leq 1{,}000$, displayed on a log x-axis (linear density y-axis). The vertical dashed and dotted lines give the median (6) and mean (24.9) of this subset; the mean across all researchers with $S > 0$ is 45.2. Most researchers had an S-index under 1,000. The highest had $S = 12{,}010$. The full distribution can be seen in \hyperref[fig:S2]{Figure~\ref*{fig:S2}}.}
  \label{fig:S1}
\end{figure}

\begin{figure}[!htbp]
  \centering
  \includegraphics[width=0.90\textwidth]{figures/fig2-metric-distributions.png}
  \par\medskip
  \includegraphics[width=0.89\textwidth]{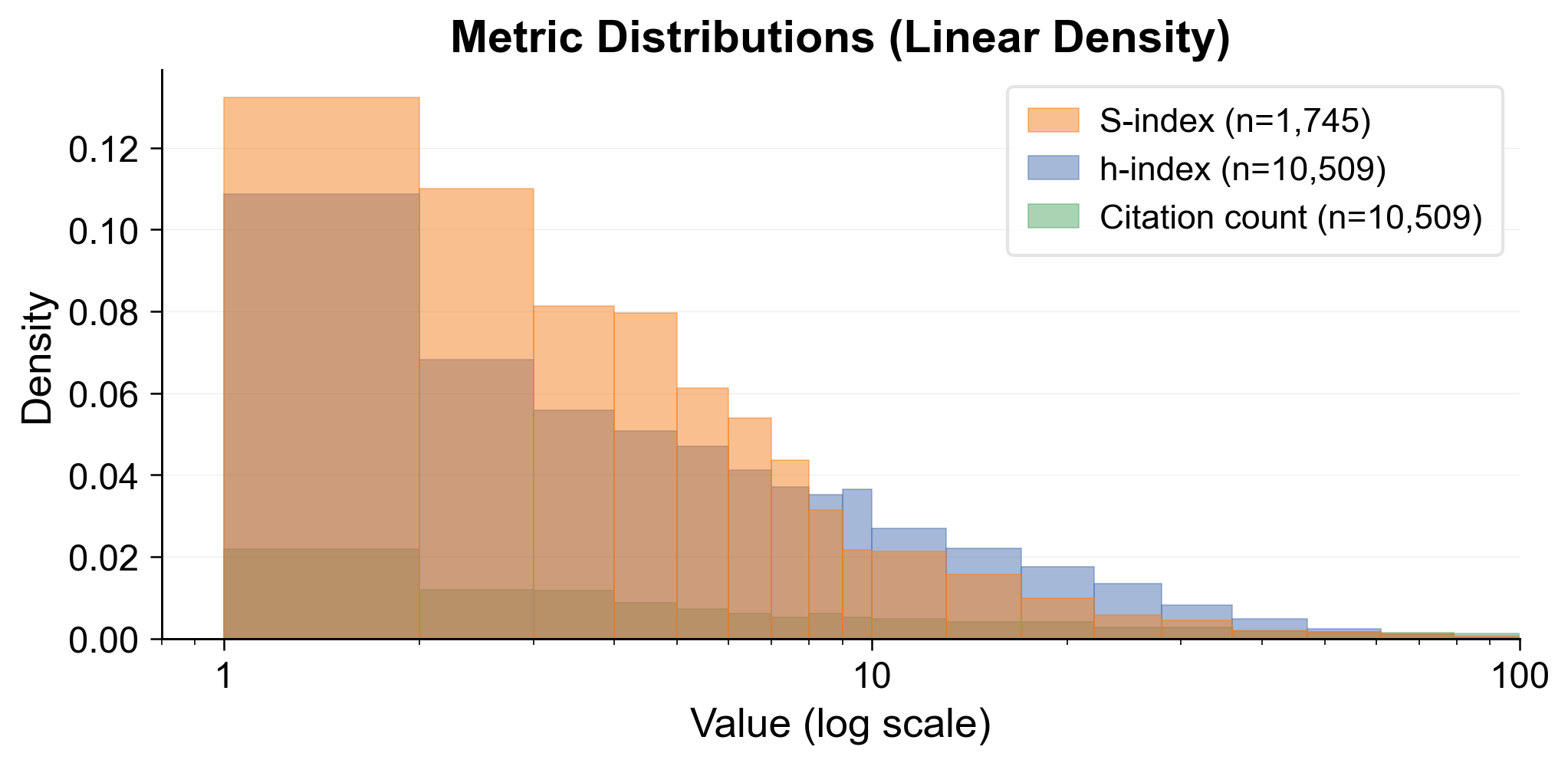}
  \par\medskip
  \caption{General shape of the S-index, h-index, and citation count distributions for scientists with non-zero metric scores. The top panel uses a log-log scale to better visualize the tail of the distribution, while the bottom panel uses a linear y-axis (density) with the log x-axis restricted to 100. Notice that the S-index is not as compressed as the h-index, but not as heavy-tailed as citation count.}
  \label{fig:S2}
\end{figure}

Among the final 13,627 researchers, 1,745 (12.8\%) had an S-index greater than zero, while 11,882 (87.2\%) had $S = 0$, indicating that most dataset creators have not yet had their data formally cited in a scientific output indexed by OpenAlex. (For this pilot study, we did not include any informal citation detection, which could reduce the proportion of researchers with $S = 0$.) Among those with $S > 0$, the distribution is heavily right-skewed with a median of 6 and a mean of 45.2 (\hyperref[fig:S1]{Figures~\ref*{fig:S1} and~}\hyperref[fig:S2]{\ref*{fig:S2}}). This heavy tail may reflect the outsized influence of foundational datasets and widely used research tools, as well as misclassified non-data resources (discussed below).

The highest S-index values in the sample ($S = 12{,}010$, $8{,}483$, and $6{,}233$) belong to the authors of psychological tests and a Census report that were indexed as datasets, not deposits of research data. Together these three account for 33.9\% of the summed $S$ of all researchers with $S > 0$; excluding them lowers the mean from 45.2 to 29.9. The far-right tail of the S-index distribution may therefore be dominated by resources misclassified as datasets by upstream metadata providers. Beyond the single software-package outlier removed above, we did not systematically detect or filter these out except during the hidden steward review.

\subsection{Does the S-index Provide New Information?}

We first ask how much information the S-index adds beyond traditional metrics. Independence alone does not prove the S-index measures something meaningful—that is the purpose of the known-groups validation in the next subsection—but a metric that is merely a proxy for the h-index would add nothing. We assess association and information overlap using correlation and conditional entropy.

\begin{figure}[!htbp]
  \centering
  \includegraphics[width=0.60\textwidth]{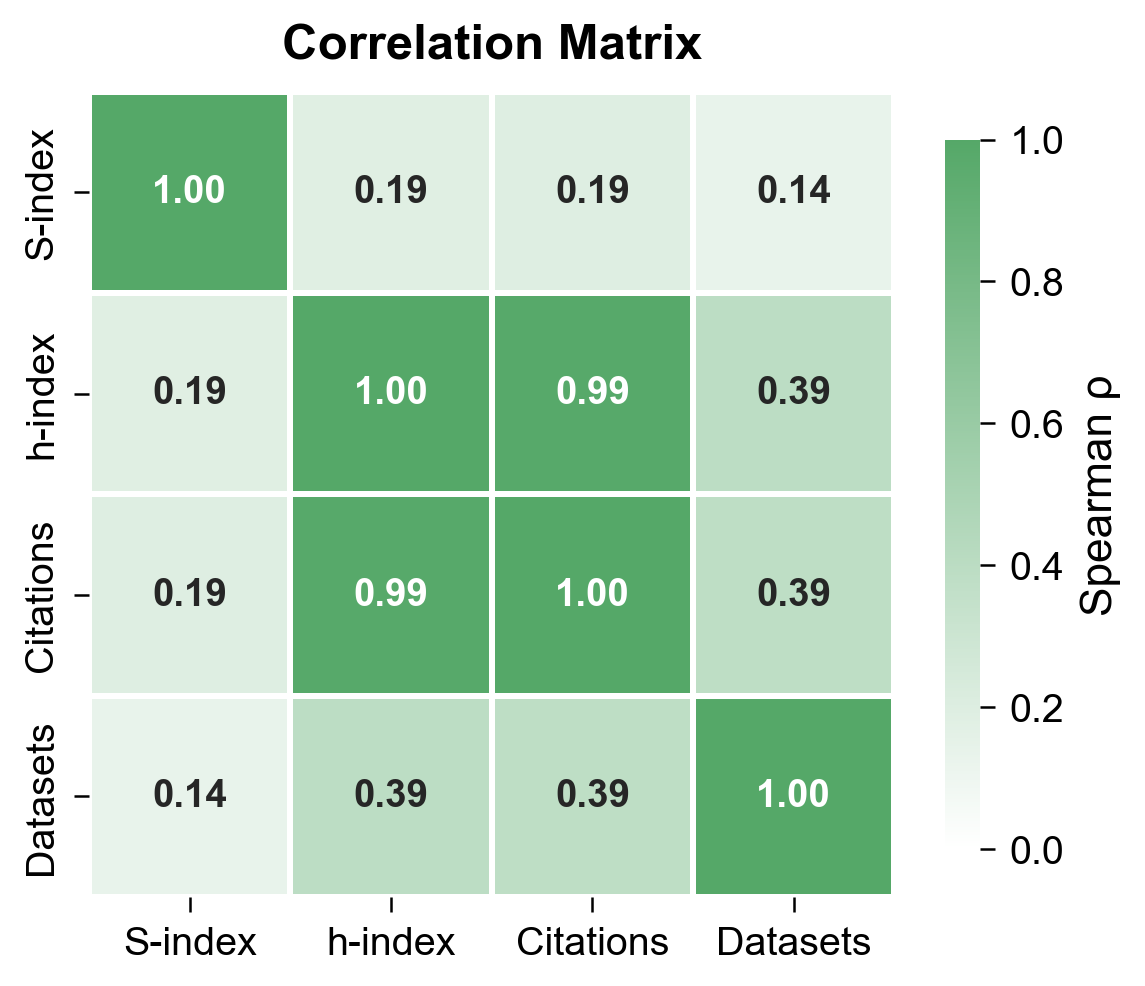}
  \caption{Correlation matrix (Spearman $\rho$) between S-index, h-index, citation count, and number of datasets ($n = 13{,}627$).}
  \label{fig:S3}
\end{figure}

We use Spearman rank correlation because S-index, h-index, and citation count are all heavily right-skewed with many zero values, and because it is robust to outliers and captures monotonic rather than strictly linear relationships.

The S-index shows only weak association with the other three metrics (\hyperref[fig:S3]{Figure~\ref*{fig:S3}}), while h-index and citation count are nearly perfectly rank-correlated with each other. All correlations are statistically significant ($p < 0.001$). The weak Spearman correlations with h-index and citation count suggest that the S-index captures a different dimension of scholarly impact. The correlation with number of datasets is also weak, indicating that simply having more datasets does not predict a higher S-index. This is expected: because we aggregate users across datasets, what matters is not how many datasets a researcher creates, but whether others use them. Across all four domains, the Spearman $\rho$ between S-index and traditional metrics remains below 0.35, confirming weak association regardless of discipline. Note that the weak correlations are not an artifact of the many zeros: among researchers with $S > 0$, $\rho = 0.190$ with h-index and $0.218$ with citation count.

Next, we formalize how much new information the S-index provides using normalized conditional entropy, $H(S \mid M)/H(S)$, which is the fraction of S-index information that remains unpredictable after knowing traditional metric $M$. We divide by $H(S)$ to normalize the result to a 0–100\% scale, making it comparable across populations and metrics; 100\% indicates independence and 0\% indicates perfect prediction. Within each population, we discretize each metric into up to ten quantile bins (dropping duplicate bin edges). Because 87.2\% of researchers have $S = 0$, full-sample discretization collapses $S$ into two bins ($S \leq 2$ and $S > 2$), so the $S > 0$ subset (nine $S$ bins) provides the more informative test.

\begin{bodytable}
\begin{tabular}{@{}lcc@{}}
\toprule
  \textbf{Population} & \textbf{vs. h-index} & \textbf{vs. Citation count} \\
\midrule
  \textbf{All researchers ({\boldmath $n = 13{,}627$})} & 95.7\% & 95.2\% \\
  \textbf{{\boldmath $S > 0$} only ({\boldmath $n = 1{,}745$})} & 98.2\% & 96.9\% \\
\bottomrule
\end{tabular}
\end{bodytable}

Among researchers with $S > 0$, 98.2\% of S-index information remains after conditioning on h-index and 96.9\% after conditioning on citation count, with similarly high ratios across all four scientific domains (table below). Because binned entropy estimates are biased slightly downward in smaller samples—even unrelated metrics score below 100\% by chance—we also computed bias-adjusted values via 1,000 random permutations (shown in parentheses). This adjustment only raises the ratios (to 99.0\% versus h-index and 97.9\% versus citation count overall), meaning the uncorrected values above are conservative.

\begin{bodytable}
\begin{tabular}{@{}lccc@{}}
\toprule
  \textbf{Domain ({\boldmath $S > 0$} only)} & \textbf{{\boldmath $n$}} & \textbf{vs. h-index} & \textbf{vs. Citation count} \\
\midrule
  Life Sciences & 224 & 90.6\% (99.9\%) & 89.6\% (98.9\%) \\
  Health Sciences & 303 & 94.8\% (100.0\%) & 93.4\% (99.5\%) \\
  Physical Sciences & 657 & 96.6\% (99.0\%) & 96.2\% (98.9\%) \\
  Social Sciences & 537 & 95.2\% (98.2\%) & 92.8\% (96.2\%) \\
\bottomrule
\end{tabular}
\end{bodytable}

After adjustment, at least 96\% of S-index information remains in every domain, confirming that the lower uncorrected ratios in smaller domains reflect sample size rather than greater overlap with traditional metrics. Knowing a researcher’s h-index or citation count thus leaves almost all uncertainty about their S-index unresolved. Combined with the known-groups validation below, this suggests that the S-index captures a genuinely distinct dimension of research contribution.

\subsection{Known-Groups Validation: Does the S-index Measure Data Sharing Impact?}

We test whether authors of data papers have higher S-indices than matched researchers without publications in selected data-focused journals, using such publications as an indicator of investment in data sharing. Data paper authors were identified as researchers who have published in \textit{Scientific Data}, \textit{Earth System Science Data}, \textit{GigaScience}, or \textit{Biodiversity Data Journal}. These journals were chosen because they impose strict data availability requirements, including mandatory repository deposits with persistent identifiers and peer review of the data itself. Further work could be done to choose more or better proxy journals.

To control for academic seniority and productivity, each of the 304 data paper authors was matched 1:1, without replacement (seed 42), to a control researcher with the same primary scientific domain and the same h-index. This yielded 295 matched pairs; nine authors with high h-indices had no exact match. Citation count was not a matching variable, yet it remained balanced between groups (standardized mean difference = 0.027); we also repeat the comparison with citation-matched controls below.

We found data paper authors were about 2.6 times as likely to have $S > 0$ as matched controls (39.0\% vs. 14.9\%). Authors outscored controls 36.6\% of the time versus 10.5\% for the reverse; 52.9\% were ties (both $S = 0$). One-sided tests confirm this is highly significant: exact paired test of $S > 0$, $p = 1.7 \times 10^{-11}$; exact sign test of wins versus losses, $p = 1.8 \times 10^{-11}$; Wilcoxon signed-rank test, $p = 5.0 \times 10^{-12}$ (Benjamini–Hochberg adjusted across the tested comparisons in the table below, $p = 2.0 \times 10^{-11}$). The Wilcoxon test remained significant ($p < 0.001$) in all 500 random draws of eligible controls. When restricted to the 139 pairs where at least one member had $S > 0$, authors outscored controls in 77.7\% of pairs, with a median S-index of 6 vs. 0.

\begin{figure}[!htbp]
  \centering
  \includegraphics[width=\textwidth]{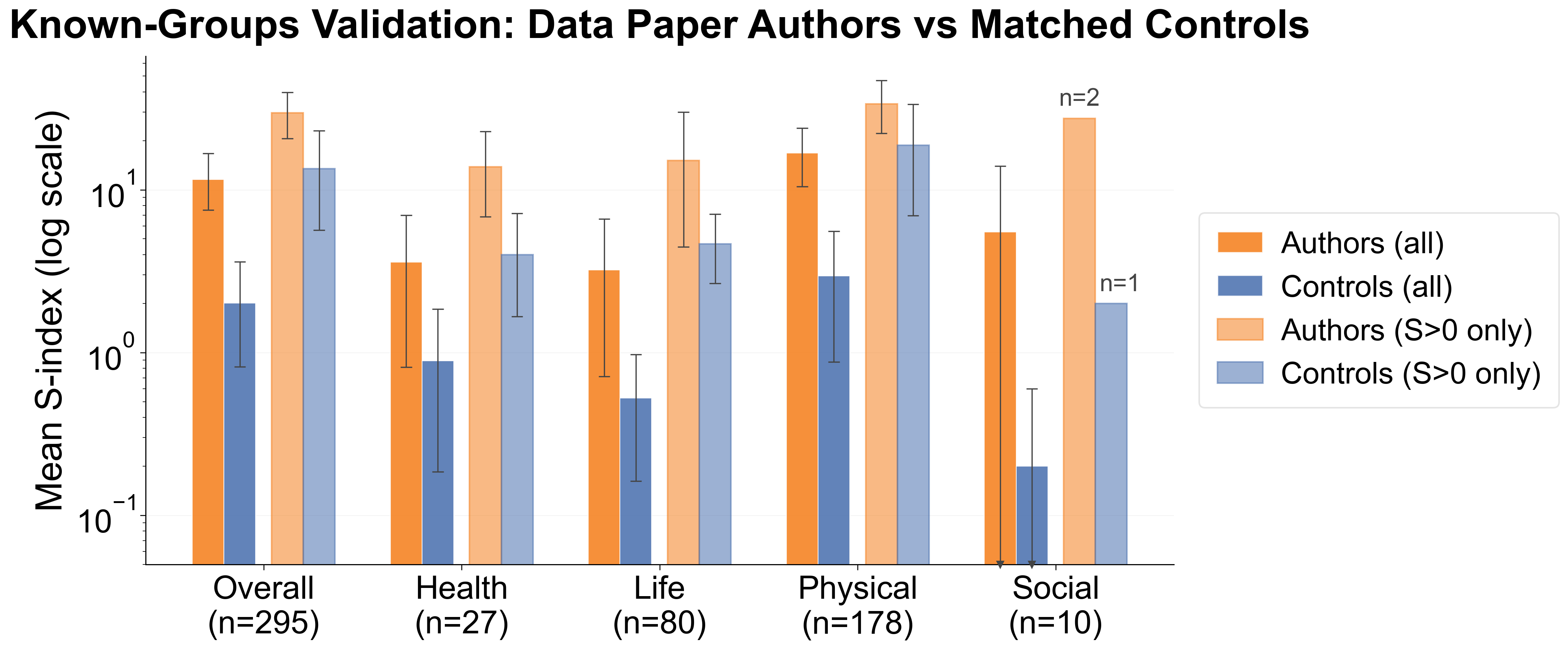}
  \caption{Mean S-index for data paper authors (orange) and matched controls (blue) across domains (log scale; 295 matched pairs). Darker bars: all pairs; lighter bars: only researchers with $S > 0$ in each group. Error bars are 95\% bootstrap confidence intervals of the mean; downward triangles mark intervals extending below the axis.}
  \label{fig:S4}
\end{figure}

Data paper authorship is strongly associated with higher S-indices (\hyperref[fig:S4]{Figure~\ref*{fig:S4}}). This association is concentrated in Physical Sciences, which supplies 84 of the 108 author wins and where authors are about 3.2 times as likely to have $S > 0$ as controls (50.0\% vs. 15.7\%). This may reflect the influence of journals like \textit{Earth System Science Data} that publish descriptions of large-scale, reusable environmental datasets. Life Sciences and Health Sciences do not reach significance. Social Sciences ($n = 10$) falls below our 15-pair threshold for domain-level testing.

\begin{wide}
\begin{bodytable}
\footnotesize
\setlength{\tabcolsep}{4pt}
\begin{tabularx}{\linewidth}{@{}ll*{6}{>{\centering\arraybackslash}X}>{\centering\arraybackslash}p{1.9cm}c@{}}
\toprule
  \textbf{Domain} & \textbf{Pair filter} & \textbf{Pairs} & \textbf{Author wins} & \textbf{Ties} & \textbf{Control wins} & \textbf{Authors with {\boldmath $S > 0$} (\%)} & \textbf{Controls with {\boldmath $S > 0$} (\%)} & \textbf{Wilcoxon {\boldmath $p$} (adj.)} & \textbf{Sig.} \\
\midrule
  All Domains & All pairs & 295 & 108 & 156 & 31 & 39.0 & 14.9 & $2.0 \times 10^{-11}$ & *** \\
  All Domains & $S > 0$ pairs & 139 & 108 & 0 & 31 & 82.7 & 31.7 & — &  \\
\addlinespace[3pt]
  Life Sciences & All pairs & 80 & 15 & 57 & 8 & 21.2 & 11.2 & 0.080 &  \\
  Life Sciences & $S > 0$ pairs & 23 & 15 & 0 & 8 & 73.9 & 39.1 & — &  \\
\addlinespace[3pt]
  Health Sciences & All pairs & 27 & 7 & 15 & 5 & 25.9 & 22.2 & 0.111 &  \\
  Health Sciences & $S > 0$ pairs & 12 & 7 & 0 & 5 & 58.3 & 50.0 & — &  \\
\addlinespace[3pt]
  Physical Sciences & All pairs & 178 & 84 & 77 & 17 & 50.0 & 15.7 & $4.4 \times 10^{-10}$ & *** \\
  Physical Sciences & $S > 0$ pairs & 101 & 84 & 0 & 17 & 88.1 & 27.7 & — &  \\
\addlinespace[3pt]
  Social Sciences & All pairs & 10 & 2 & 7 & 1 & 20.0 & 10.0 & — & N/A \\
  Social Sciences & $S > 0$ pairs & 3 & 2 & 0 & 1 & 66.7 & 33.3 & — &  \\
\bottomrule
\end{tabularx}
\end{bodytable}

{\footnotesize\noindent\textit{*** adjusted $p < 0.001$ (Benjamini–Hochberg adjusted across the tested comparisons: all domains and the three domains with at least 15 pairs). “$S > 0$ pairs” denotes pairs in which at least one member has $S > 0$; these rows are descriptive and not separately tested because the Wilcoxon test already ignores tied pairs and yields the same $p$-value. Social Sciences was not tested (fewer than 15 pairs).}\par}
\end{wide}
\smallskip

Matching on citation count instead of h-index (each control within approximately 10\% of the author’s citation count) yields the same overall result across 303 matched pairs: authors won 109 pairs and controls won 33 (Wilcoxon $p = 2.8 \times 10^{-11}$ unadjusted, $5.5 \times 10^{-11}$ Benjamini–Hochberg adjusted; $p < 0.001$ in all 500 random draws of eligible controls). Physical Sciences remains highly significant (180 pairs; $p < 0.001$ in all draws). Life Sciences (85 pairs) and Health Sciences (28 pairs) are not consistently significant across the 500 draws.

Note that 61.0\% of the 295 h-index-matched data paper authors still have $S = 0$, though this is substantially lower than the 87.2\% rate across all researchers. This is expected given the current state of data citation infrastructure. Formal data citation remains uncommon, and our pilot used only core OpenAlex. Adding the expansion corpus would increase coverage of dataset records. Missing citation links can reduce observed $S$, while misclassified resources and author-identity errors can inflate or deflate it.

\subsection{Hidden Stewards: Does the S-index Identify Overlooked Contributors?}

\begin{figure}[!htbp]
  \centering
  \includegraphics[width=0.64\textwidth]{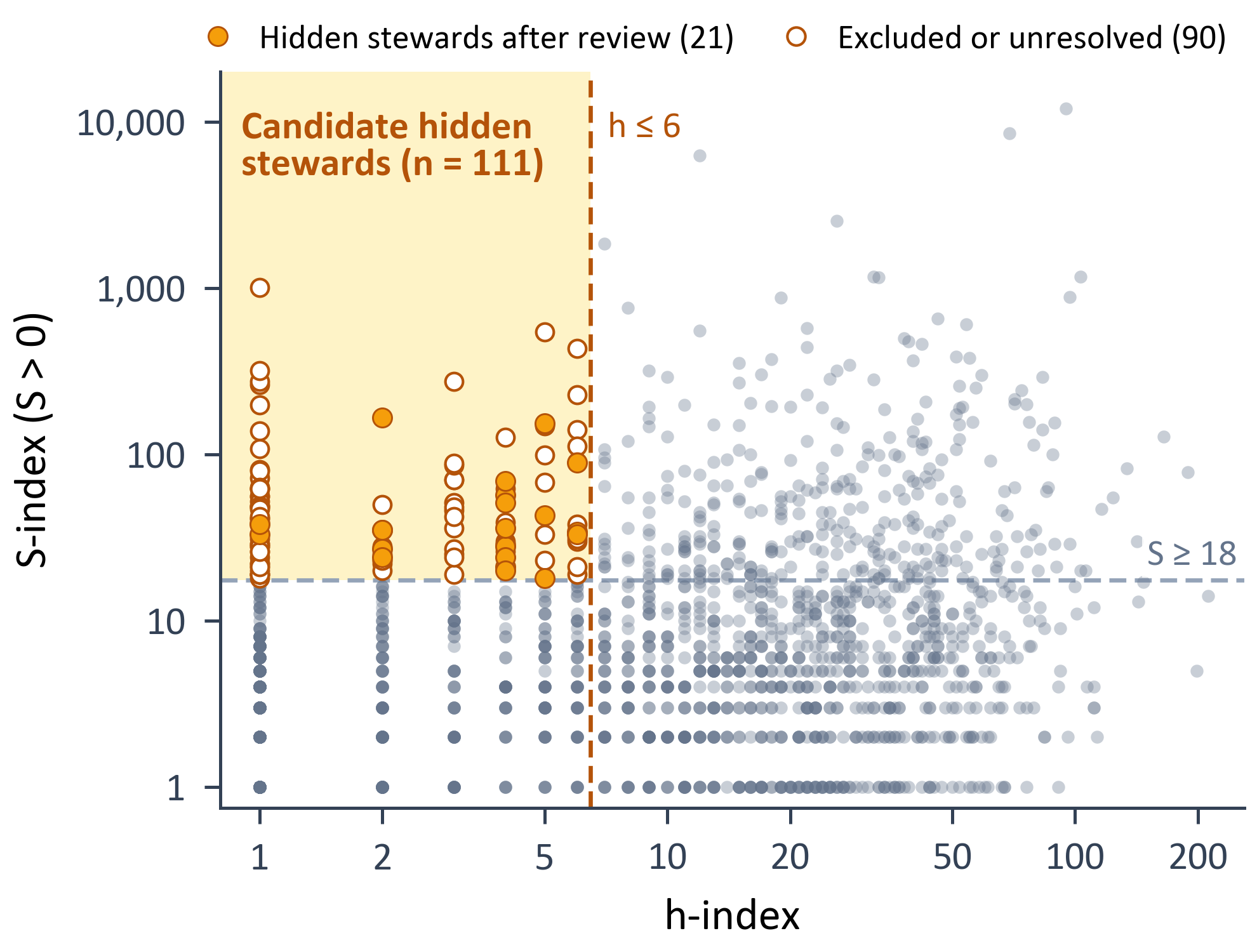}
  \caption{S-index versus h-index for all 1,745 researchers with $S > 0$ (log-log axes; all have $h \geq 1$). The shaded upper-left quadrant ($S \geq 18$, $h \leq 6$) contains the 111 candidate hidden stewards identified against h-index: filled points mark the 21 candidates retained after review, and open points mark the 90 excluded (88) or unresolved (2) candidates.}
  \label{fig:S5}
\end{figure}

We identify candidate hidden stewards as researchers in the top quartile of S-index among those with $S > 0$ ($S \geq 18$) whose traditional metric is at or below the full-sample median ($n = 13{,}627$; h-index $\leq 6$ or citation count $\leq 191$). We found 111 candidates using h-index ($S \geq 18$, $h \leq 6$; \hyperref[fig:S5]{Figure~\ref*{fig:S5}}) and 91 using citation count ($S \geq 18$, citations $\leq 191$). The lists are highly overlapping (88 researchers are on both; 114 in total). Candidates appear across all domains. Before review, 6.4\% of researchers with $S > 0$ qualify as hidden steward candidates using h-index and 5.2\% using citation count. Below are candidates recalculated at the domain level, using thresholds computed within each domain (so the counts need not sum to 111; 120 profiles in total). These domain-level counts are unreviewed, and 24 of the 120 profiles fall outside the 114 candidates we reviewed.

\begin{bodytable}
\begin{tabular}{@{}lcc@{}}
\toprule
  \textbf{Domain} & \textbf{Candidates (vs. h-index)} & \textbf{Of {\boldmath $S > 0$} in domain} \\
\midrule
  Life Sciences ($S \geq 13$, $h \leq 10$) & 25 & 11.2\% \\
  Health Sciences ($S \geq 20$, $h \leq 10$) & 32 & 10.6\% \\
  Physical Sciences ($S \geq 18$, $h \leq 7$) & 42 & 6.4\% \\
  Social Sciences ($S \geq 18$, $h \leq 3$) & 21 & 3.9\% \\
\bottomrule
\end{tabular}
\end{bodytable}

We then reviewed all 114 candidates using internet-connected LLM agents (Claude Opus 5.5 and ChatGPT 6.1 Sol), excluding only clear problems. Of the 114 candidates, 21 were retained, 2 remained unresolved because their OpenAlex profiles could no longer be verified, and 91 were excluded. All 23 retained or unresolved candidates were among the 111 identified against h-index. Recorded primary reasons for exclusion were resource problems (61; e.g., article metadata, software, reports, or other non-data records), profile fragments whose fuller profile is above both traditional-metric cutoffs (18), and identity problems such as merged profiles (12). The screen therefore requires substantial verification before being interpreted as evidence of overlooked data stewardship.

Below are three examples retained after review, with their pilot metrics; names are withheld. Note that, because we source our data from OpenAlex, h-index and citation count here can differ from Google Scholar’s. (These are illustrative examples drawn from the data, not claims that these specific researchers are professionally overlooked.)

\begin{bodytable}
\begin{tabularx}{\textwidth}{@{}lccc>{\raggedright\arraybackslash}X@{}}
\toprule
  \textbf{Researcher} & \textbf{S-index} & \textbf{h-index} & \textbf{Citations} & \textbf{Description} \\
\midrule
  Researcher A & 166 & 2 & 25 & Credited with the analysis notebooks for a widely reused national COVID-19 case dataset shared on Zenodo (one of nine creators) \\
  Researcher B & 18 & 5 & 191 & Sole creator of a deposited global land-use model-output dataset (climate change projections) on Zenodo \\
  Researcher C & 28 & 4 & 62 & Field linguist who deposited endangered-language fieldwork data on Zenodo, including a wordlist (sole creator); also a coauthor of a large cross-linguistic database \\
\bottomrule
\end{tabularx}
\end{bodytable}

\subsection{Robustness with Citation Count}

We assessed robustness by repeating the correlation, entropy, hidden steward, and known-groups analyses using citation count as the comparison metric in place of h-index. Results were consistent across all analyses, and the two hidden steward candidate lists overlapped substantially (88 shared profiles; 114 unique candidates in total). The table below summarizes the results. The analysis code (\url{https://github.com/taomsakal/S-index-analytics}) contains detailed numbers and figures.

\begin{bodytable}
\begin{tabularx}{\textwidth}{@{}l>{\raggedright\arraybackslash}X>{\raggedright\arraybackslash}X@{}}
\toprule
  \textbf{Analysis} & \textbf{vs. h-index} & \textbf{vs. Citation count} \\
\midrule
  \textbf{Spearman correlation} & 0.187 & 0.193 \\
  \textbf{Conditional entropy (all researchers)} & 95.7\% & 95.2\% \\
  \textbf{Conditional entropy ({\boldmath $S > 0$} only)} & 98.2\% & 96.9\% \\
  \textbf{Hidden steward candidates} & 111 & 91 \\
  \textbf{Known-groups (overall)} & Data paper authors have higher $S$ (295 h-index-matched pairs; $p < 0.001$ in all 500 draws) & Data paper authors have higher $S$ (303 citation-matched pairs; $p < 0.001$ in all 500 draws) \\
\bottomrule
\end{tabularx}
\end{bodytable}

\subsection{Limitations}

This pilot study has the following limitations.

\begin{enumerate}
  \item\label{lim:1} \textbf{Citation completeness.} Our pilot implementation counts only researchers who formally cite a dataset with a trackable persistent identifier. Much data reuse goes formally uncited, appearing instead as informal mentions or accession numbers in methods sections, or occurring through private sharing. Missing citations therefore reduce observed S-indices. AI-enhanced informal citation detection could help address this gap.
  \item \textbf{Resource misclassification.} Software, tests, reports, article metadata, and other non-data resources are sometimes labeled as “dataset” when deposited. This means some of the highest S-index values in our sample belong to the authors of such resources rather than shared research data. Software accounted for only 8 of the 61 resource exclusions in our hidden steward review, so software keywords alone would not catch most cases.
  \item \textbf{Name disambiguation.} OpenAlex author disambiguation is imperfect. Errors in dataset-creator profiles can misattribute or split dataset portfolios; errors in citing-author profiles can merge distinct users or count one user multiple times. The direction of bias depends on where the error occurs. While investigating outliers, we manually removed one profile whose display name combined two people, and the hidden steward review uncovered further identity errors and profile fragments; undetected errors therefore likely remain. Some institutional profiles may also remain despite screening. Widespread adoption of ORCID iDs would mitigate this issue.
  \item \textbf{Data coverage.} Our analysis relied on OpenAlex’s core corpus, excluding its expansion pack (XPAC). The expansion corpus adds repository records, including additional DataCite records, beyond those already in the core corpus. These records require further cleaning. While we had enough data for a pilot study without XPAC, future analyses with it can improve coverage. Some sampled researchers had their datasets only in XPAC, so their S-indices could not be measured; we removed these profiles (317 researchers; see data collection above).
  \item \textbf{Domain-specific validity of the known-groups proxy.} Data paper authorship in top data journals is a stronger proxy for impactful data sharing in some domains than others. Future validations should employ domain-specific proxies better tailored to each field’s sharing norms.
\end{enumerate}

These limitations, especially resource misclassification and identity errors, weaken the hidden steward finding, and their effect on the correlation and known-groups results has not been quantified. Separately, \hyperref[lim:1]{Limitation~\ref*{lim:1}} (citation completeness) biases S-index values in this pilot study downward. These major issues, combined with the small subsample we used, are why we consistently refer to this as a pilot study.

\clearpage
\section{Cost Breakdown}\label{sec:S2}

We estimate annual infrastructure and data-access costs of \$13,500 to \$50,500, with development and maintenance labor contributed in kind. Here we present a cost breakdown and some thoughts on the sustainability of the index.

\subsection{Data Access}

The S-index relies on linking datasets to the scientific outputs that cite them, then identifying the authors of those outputs. This requires access to large scholarly databases. Fortunately, OpenAlex already covers many of these, including DataCite, Crossref, and ORCID. OpenAlex provides a free public snapshot; access terms and coverage vary across providers. Together, these open sources provide broad coverage without requiring paid database access. Commercial databases like Scopus and Web of Science are not required for a functional S-index. However, if desired, commercial databases can be added later through institutional partnerships.

\subsection{Infrastructure}

The primary infrastructure costs are database hosting and cloud storage (to store and query local copies of these databases) alongside server instances (to run the web application and calculate S-index values). While we also include cost estimates for API usage, by downloading the full databases locally we can avoid rate limits and ensure fast and reliable calculations. We estimate annual infrastructure and data-access costs as follows:

\begin{bodytable}
\begin{tabularx}{\textwidth}{@{}>{\raggedright\arraybackslash}p{3.6cm}>{\raggedright\arraybackslash}p{2.9cm}>{\raggedright\arraybackslash}X@{}}
\toprule
  \textbf{Component} & \textbf{Annual Cost} & \textbf{Notes} \\
\midrule
  Cloud storage (2–6 TB) & \$500–\$2,000 & S3 Standard or equivalent; includes raw databases, indexes, and working copies. \\
  Server instances & \$1,000–\$5,000 & EC2 instances (5–10 shared) for web servers and computation. \\
  Database hosting (PostgreSQL) & \$10,000–\$20,000 & Managed PostgreSQL (e.g., RDS db.r6g.large) with 1–2 TB storage and backups. \\
  Caching (Redis) & \$1,000–\$3,500 & In-memory data storage to lighten database load and improve response times. \\
  Web hosting & \$1,000–\$3,000 & Load balancer, web application firewall, SSL certificates, and domain. \\
  OpenAlex API & \$0+ & Free public snapshot (CC0 license); the API is metered with a free daily allowance. Premium access may be unnecessary. \\
  DataCite API & \$0+ & Free and open; GraphQL and REST APIs available without subscription. Likely unneeded, as OpenAlex covers DataCite. \\
  Crossref API & \$0–\$11,000 & Free annual bulk file available;\cite{ref25} Metadata Plus subscription (\$3.3K–\$11K for organizations with \$1M to under \$10M in annual revenue or expenses) required for monthly snapshots.\cite{ref26} May be unneeded, as OpenAlex provides much of this data. \\
  ORCID API & \$0–\$6,000 & Public API is free; ORCID Member API (\$4.8K–\$6K) provides enhanced access and support.\cite{ref27} May be unneeded, as OpenAlex provides much of this data. \\
\midrule
  \textbf{Total} & \textbf{\$13,500–\$50,500} & Lower end assumes free API tiers; upper end includes premium subscriptions, which may be offset by partnerships. \\
\bottomrule
\end{tabularx}
\end{bodytable}

These calculations assume around 100,000 queries per day, which translates to tens of thousands of daily users. Resources can be dynamically scaled with usage, so lower usage would reduce total costs. These costs also assume no partnerships with data infrastructure providers to make the index native on their platforms.

While the core calculation is cheap, including the optional AI-powered detection of informal citations can greatly increase cost. Estimates vary widely, depending on the exact implementation and models used. Using GPT-4o mini’s published token prices as an illustrative baseline,\cite{ref28} screening with 4,600 input tokens and 100 output tokens per paper costs about \$750 per million papers. Prefiltering to 500 input tokens and 17 output tokens per paper reduces this to about \$85 per million papers. Budgeting \$0.005–\$0.03 per flagged paper for a frontier model to verify and retrieve the DOI gives \$5,000–\$30,000 per million flagged papers. Covering a corpus of 200 million papers in which 20\% contain an informal citation would then cost between \$217,000 and \$1,350,000. More sophisticated pipelines incorporating existing work on informal citation detection or targeting only fields or time periods where informal citations are common could drastically reduce this cost.

\subsection{Development and Sustainability}

The S-index is designed for community-driven development and maintenance. The core calculation is straightforward, and the codebase is open source. This mirrors how the h-index itself was developed by a working physicist,\cite{ref12} not by a dedicated software team.

Under this model, the initial production build is performed by a technically skilled researcher as part of their existing role, with the scientific community contributing repository connectors, documentation, bug fixes, and field-specific adaptations over time. This means labor is contributed in kind.

If supplemental contracted development is needed, we estimate 300–500 hours at \$50–\$75/hour (\$15,000–\$37,500 one-time), with ongoing maintenance of 50–100 hours annually (\$2,500–\$7,500/year). However, our open-source approach is designed to minimize these costs through community contributions.

\clearpage
\section{Web Interface}\label{sec:S3}

\begin{figure}[!htbp]
  \centering
  \includegraphics[width=\textwidth]{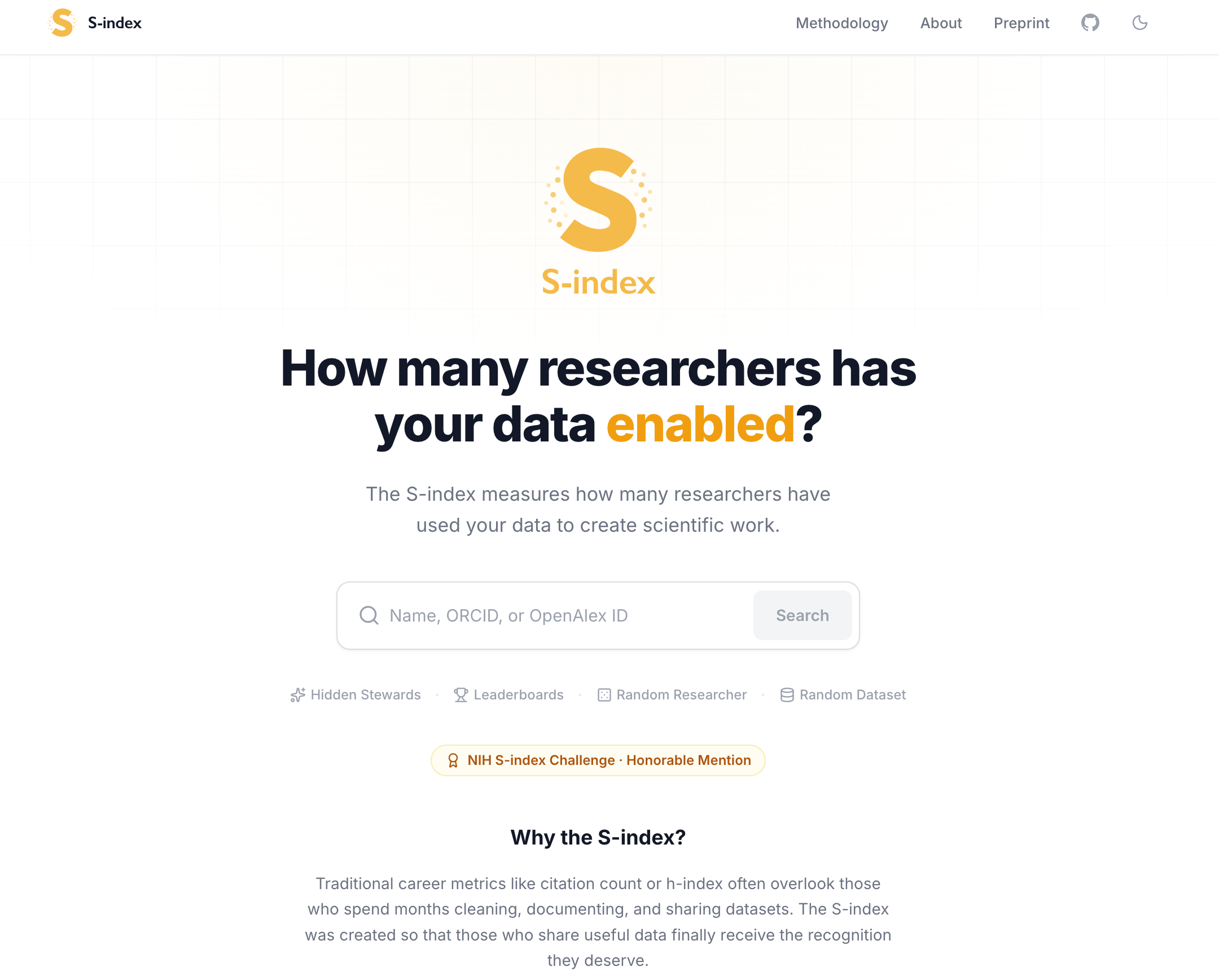}
  \caption{Landing page of the web interface prototype. A researcher can be looked up by name, ORCID iD, or OpenAlex ID.}
  \label{fig:S6}
\end{figure}

\begin{figure}[p]
  \centering
  \captionsetup{skip=5pt}
  \includegraphics[width=0.79\textwidth]{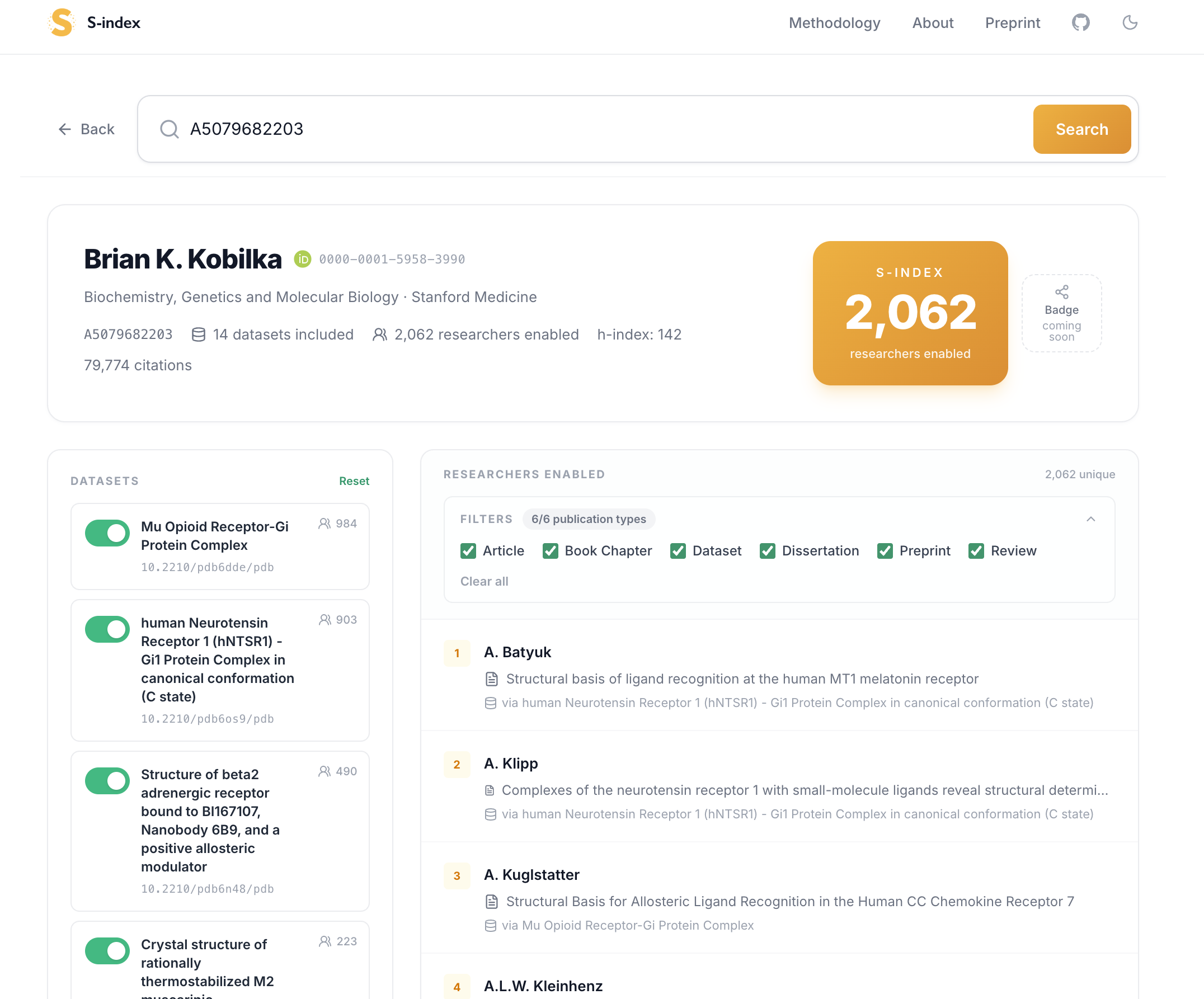}
  \caption{Researcher page, showing the S-index, the datasets that contribute to it (each can be switched off), and the researchers enabled, with filters by output type.}
  \label{fig:S7}
  \vspace{7pt}
  \includegraphics[width=0.79\textwidth]{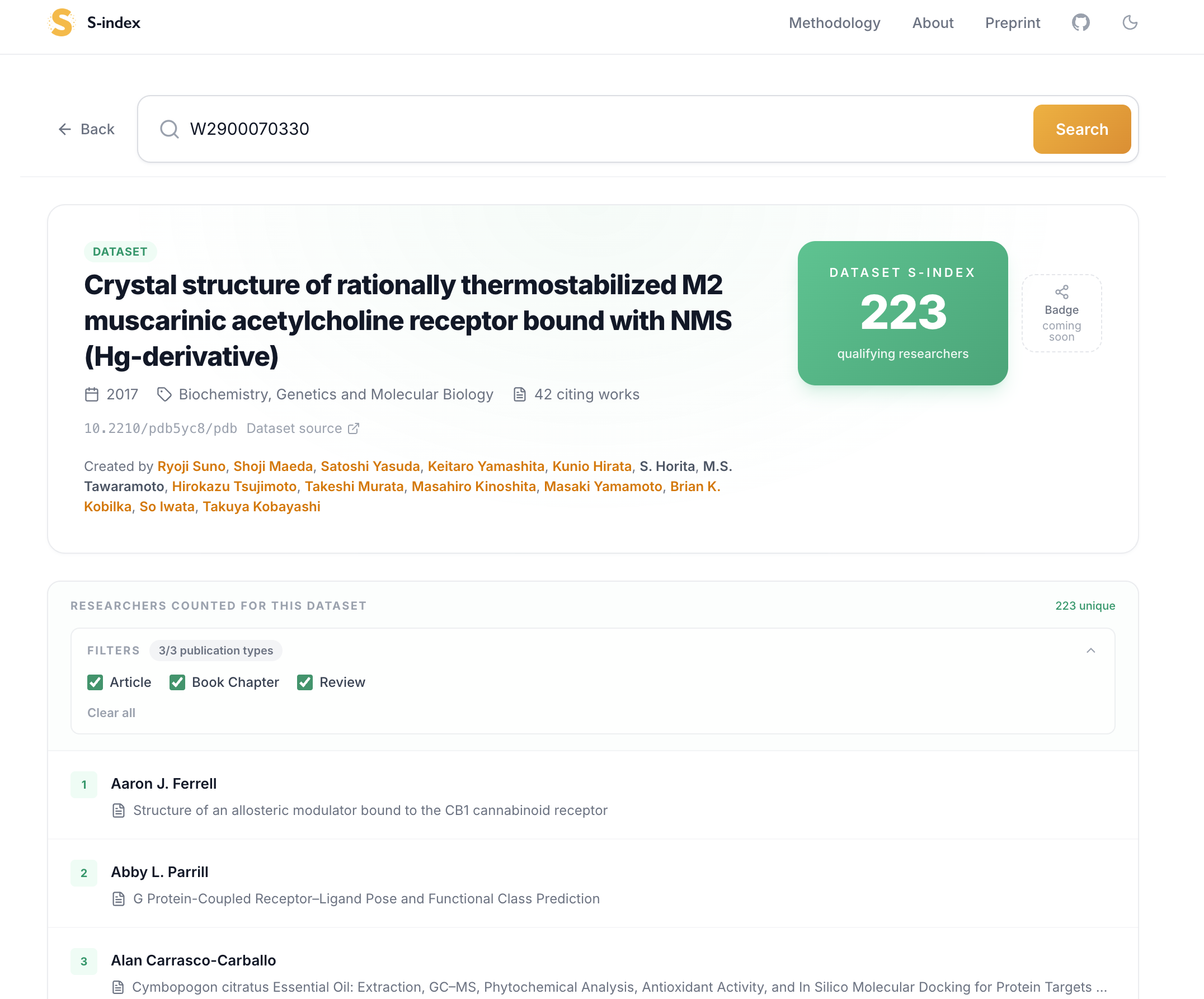}
  \caption{Dataset page, showing the dataset-level S-index and the researchers counted for that dataset.}
  \label{fig:S8}
\end{figure}

The S-index has a simple web interface, designed to make it frictionless for a researcher to find their index. The screenshots below (\hyperref[fig:S6]{Figures~\ref*{fig:S6}–\ref*{fig:S8}}) are from the current prototype.

At the time of writing, the prototype is available at \href{https://s-index.science}{s-index.science}. As we may not maintain the website indefinitely, the source code for the site is also available on GitHub at \url{https://github.com/szakal-byt3/s-index-backend} and \url{https://github.com/szakal-byt3/s-index-frontend}.

\begin{thebibliography}{99}
\bibitem{ref1}
Final NIH Policy for Data Management and Sharing. NOT-OD-21-013. \textit{National Institutes of Health} \url{https://grants.nih.gov/grants/guide/notice-files/NOT-OD-21-013.html} (2020).

\bibitem{ref2}
NIH Data Sharing Index (S-index) Challenge. \textit{National Institutes of Health} \url{https://www.nih.gov/challenges/nih-data-sharing-index-s-index-challenge} (accessed 19 October 2026).

\bibitem{ref3}
Patel, B. \textit{et al.} A simple and field-aware S-index for promoting and rewarding data sharing. \textit{NIH Data Sharing Index (S-index) Challenge}, first place, \url{https://scholardata.io} (2026).

\bibitem{ref4}
He, S. \textit{et al.} The SHARE Index: a unified metric for recognizing exemplary data sharing behavior. \textit{NIH Data Sharing Index (S-index) Challenge}, second place, \url{https://sharescore.org} (2026).

\bibitem{ref5}
Weber, G. \textit{et al.} Engaging key stakeholder communities to promote data sharing and reuse, and to understand impact through a composite S-index. \textit{NIH Data Sharing Index (S-index) Challenge}, third place, \url{https://datasharingindex.org} (2026).

\bibitem{ref6}
Olfson, M., Wall, M. M. \& Blanco, C. Incentivizing Data Sharing and Collaboration in Medical Research—The S-Index. \textit{JAMA Psychiatry} \textbf{74}, 5–6 (2017).

\bibitem{ref7}
Hicks, D., Wouters, P., Waltman, L., de Rijcke, S. \& Rafols, I. Bibliometrics: The Leiden Manifesto for research metrics. \textit{Nature} \textbf{520}, 429–431 (2015).

\bibitem{ref8}
Hood, A. S. C. \& Sutherland, W. J. The data-index: An author-level metric that values impactful data and incentivizes data sharing. \textit{Ecol. Evol.} \textbf{11}, 14344–14350 (2021).

\bibitem{ref9}
Callahan, A., Winnenburg, R. \& Shah, N. H. U-Index, a dataset and an impact metric for informatics tools and databases. \textit{Sci. Data} \textbf{5}, 180043 (2018).

\bibitem{ref10}
Perez-Riverol, Y. \textit{et al.} Quantifying the impact of public omics data. \textit{Nat. Commun.} \textbf{10}, 3512 (2019).

\bibitem{ref11}
Adams, K., Spadea, F., Flynn, C. \& Seneviratne, O. Assessing Scientific Contributions in Data Sharing Spaces. In \textit{Companion Proceedings of the ACM Web Conference 2023} 826–833 (Association for Computing Machinery, New York, NY, USA, 2023). \href{https://doi.org/10.1145/3543873.3587608}{doi:10.1145/3543873.3587608}.

\bibitem{ref12}
Hirsch, J. E. An index to quantify an individual’s scientific research output. \textit{Proc. Natl Acad. Sci. USA} \textbf{102}, 16569–16572 (2005).

\bibitem{ref13}
Leahey, E., Beckman, C. M. \& Stanko, T. L. Prominent but Less Productive: The Impact of Interdisciplinarity on Scientists’ Research. \textit{Adm. Sci. Q.} \textbf{62}, 105–139 (2017).

\bibitem{ref14}
Bromham, L., Dinnage, R. \& Hua, X. Interdisciplinary research has consistently lower funding success. \textit{Nature} \textbf{534}, 684–687 (2016).

\bibitem{ref15}
Mäkinen, E. I., Evans, E. D. \& McFarland, D. A. Interdisciplinary Research, Tenure Review, and Guardians of the Disciplinary Order. \textit{J. High. Educ.} \textbf{96}, 54–81 (2025).

\bibitem{ref16}
Works overview: where works come from. \textit{OpenAlex} \url{https://help.openalex.org/data/works/} (accessed 22 October 2026).

\bibitem{ref17}
Work, dataset, and author counts from the OpenAlex API. \textit{OpenAlex} \url{https://api.openalex.org} (queried 5 November 2026 using /works, /works?filter=type:dataset, and /authors; corpus=all includes expansion works).

\bibitem{ref18}
Park, H., You, S. \& Wolfram, D. Informal data citation for data sharing and reuse is more common than formal data citation in biomedical fields. \textit{J. Assoc. Inf. Sci. Technol.} \textbf{69}, 1346–1354 (2018).

\bibitem{ref19}
Kafkas, \c{S}., Kim, J.-H. \& McEntyre, J. R. Database citation in full text biomedical articles. \textit{PLoS ONE} \textbf{8}, e63184 (2013).

\bibitem{ref20}
Solatorio, A. V., Macalaba, R. \& Liounis, J. Large language models and synthetic data for monitoring dataset mentions in research papers. Preprint at \url{https://arxiv.org/abs/2502.10263} (2025).

\bibitem{ref21}
Marini, P., Santos, A., Contaxis, N. \& Freire, J. Data Gatherer: LLM-powered dataset reference extraction from scientific literature. In \textit{Proceedings of the Fifth Workshop on Scholarly Document Processing (SDP 2025)} 114–123 (Association for Computational Linguistics, 2025). \href{https://doi.org/10.18653/v1/2025.sdp-1.10}{doi:10.18653/v1/2025.sdp-1.10}.

\bibitem{ref22}
DataCite \& Make Data Count. Data Citation Corpus Data File (v4.1). \textit{Zenodo} \url{https://doi.org/10.5281/zenodo.16901115} (2025).

\bibitem{ref23}
Coleridge Initiative. Show US the Data. \textit{Kaggle} \url{https://www.kaggle.com/competitions/coleridgeinitiative-show-us-the-data} (2021).

\bibitem{ref24}
NIH announces winners of S-index Challenge to advance data sharing across biomedical research. \textit{National Eye Institute} \url{https://www.nei.nih.gov/research-and-training/research-news/nih-announces-winners-s-index-challenge-advance-data-sharing-across-biomedical-research} (2026).

\bibitem{ref25}
Crossref Public Data File. \textit{Crossref} \url{https://www.crossref.org/services/metadata-retrieval/public-data-file/} (accessed 22 October 2026).

\bibitem{ref26}
Fees. \textit{Crossref} \url{https://www.crossref.org/fees/} (accessed 22 October 2026).

\bibitem{ref27}
ORCID Membership Benefits and Fees. \textit{ORCID} \url{https://info.orcid.org/membership/} (accessed 22 October 2026).

\bibitem{ref28}
GPT-4o mini model. \textit{OpenAI API} \url{https://developers.openai.com/api/docs/models/gpt-4o-mini} (accessed 22 October 2026).

\end{thebibliography}
\end{document}